\pdfoutput=1
\documentclass[11pt,a4paper]{article}
\usepackage[utf8]{inputenc}
\usepackage[T1]{fontenc}
\usepackage{lmodern}
\usepackage[margin=2.5cm]{geometry}
\usepackage{amsmath,amssymb,amsthm}
\usepackage{graphicx}
\usepackage{booktabs}
\usepackage{tabularx}
\usepackage{array}
\usepackage{tikz}
\usetikzlibrary{arrows.meta,positioning,fit,backgrounds}
\usepackage[hidelinks]{hyperref}
\usepackage{xcolor}

\newtheorem{definition}{Definition}
\newtheorem{proposition}{Proposition}
\newtheorem{corollary}{Corollary}
\theoremstyle{remark}
\newtheorem{remark}{Remark}

\newcommand{\Hset}{\mathcal{H}}
\newcommand{\Obs}{O_{E}}
\newcommand{\LR}{\mathrm{LR}}
\newcommand{\TV}{\mathrm{TV}}

\title{When Agent Records Cannot Identify an Origin:\\
Observational Equivalence, Evidence Dependency and Evaluative Reporting in Multi-Agent Incident Forensics}
\author{Zeno Geradts\\
\small Netherlands Forensic Institute, The Hague, The Netherlands\\
\small Informatics Institute, University of Amsterdam, Amsterdam, The Netherlands}
\date{}

\begin{document}
\maketitle

\begin{abstract}
\noindent Autonomous multi-agent systems built on large language models delegate tasks, instantiate subordinate agents, exchange intermediate claims and propagate compromised states across execution boundaries. After an incident, the records that survive may be incomplete, mutually dependent, semantically inaccurate, or cryptographically intact without preserving the causal origin of the event. This paper addresses a question that precedes any attribution algorithm: when can the surviving evidence distinguish competing causal histories at all, and how should a forensic scientist report the result when it cannot? We separate the latent causal history of a system from the processes that generate and derive evidence, and we treat integrity, provenance, semantic validity and causal identifiability as distinct properties. We also distinguish the agent that executed an action, the agent that initiated the causal chain, and the human or organisation responsible, as separate propositions requiring different evidence. We define model-relative observational equivalence and the resulting candidate set of origins, and we show formally that records derived from a common source add no evidential weight beyond that source, so that likelihood ratios must not be multiplied across copies. We then give closed-form results for a two-origin model with fallible source-bound provenance, an imperfect independent witness and possibly dependent evidence loss. Two consequences are relevant to practice. First, when both channels survive, the Bayes-optimal classification accuracy equals the accuracy of the more reliable channel, whereas the likelihood ratio still depends on both; accuracy and evidential strength therefore answer different questions. Second, positive dependence between channel losses, as caused by a shared logging pipeline, reduces attainable accuracy below the value implied by an independence assumption. We translate these results into a reporting structure based on propositions, likelihood ratios and an explicit identifiability statement, and into requirements for logging, incident response and procurement. All quantitative results are analytical consequences of stated assumptions, not estimates of operational performance.
\end{abstract}


\section{Introduction}

Agents based on large language models (LLMs) increasingly combine planning, tool use, retrieval, memory and communication with other agents. Surveys describe a rapidly expanding design space of agent roles, workflows and infrastructure, together with corresponding reliability and security challenges \cite{guo2024,li2024,yu2025}. These capabilities create a forensic problem that is not reducible to inspecting a final answer or locating the last agent that executed a tool call. An incident may depend on a sequence of delegated actions, inherited state, copied claims or intermediate transformations that are only partially recorded.

A retrospective investigator may encounter several records that appear to corroborate one another but derive from a single upstream statement. A log entry may be cryptographically protected while its content is false. A timestamp may establish when a record was committed, but not when the represented event occurred. A downstream agent may repeat a claim without independently observing the event to which the claim refers. These distinctions are familiar in provenance research and digital evidence management, but they become acute when the system itself generates, transforms and propagates most of the available evidence.

Recent work addresses adjacent problems. HANSARD proposes a reference architecture for forensic readiness, runtime witnessing and graded attribution in autonomous multi-agent systems \cite{hansard}. Exhibit defines forensic answerability as a question-specific contract over typed agent records \cite{exhibit}. MATracer and the MAFL-Bench benchmark address localisation of the source agent, compromised module and contaminated units in multi-agent traces \cite{matracer}. Nian et al.\ define dimensions of agent auditability \cite{nian2026}, and Zhao et al.\ specify when a claim about an agent can be audited and when it remains undecidable because required records are missing \cite{zhao2026}. Gruber and Hilgert report an empirical forensic study of a deployed agentic assistant \cite{gruber2026}, and Wang et al.\ survey evidence tracing and execution provenance in LLM agents \cite{wang2026}. The present paper does not introduce agent forensics, runtime witnessing, provenance graphs or forensic localisation.

\begin{figure}[p]
\centering
\includegraphics[width=\textwidth]{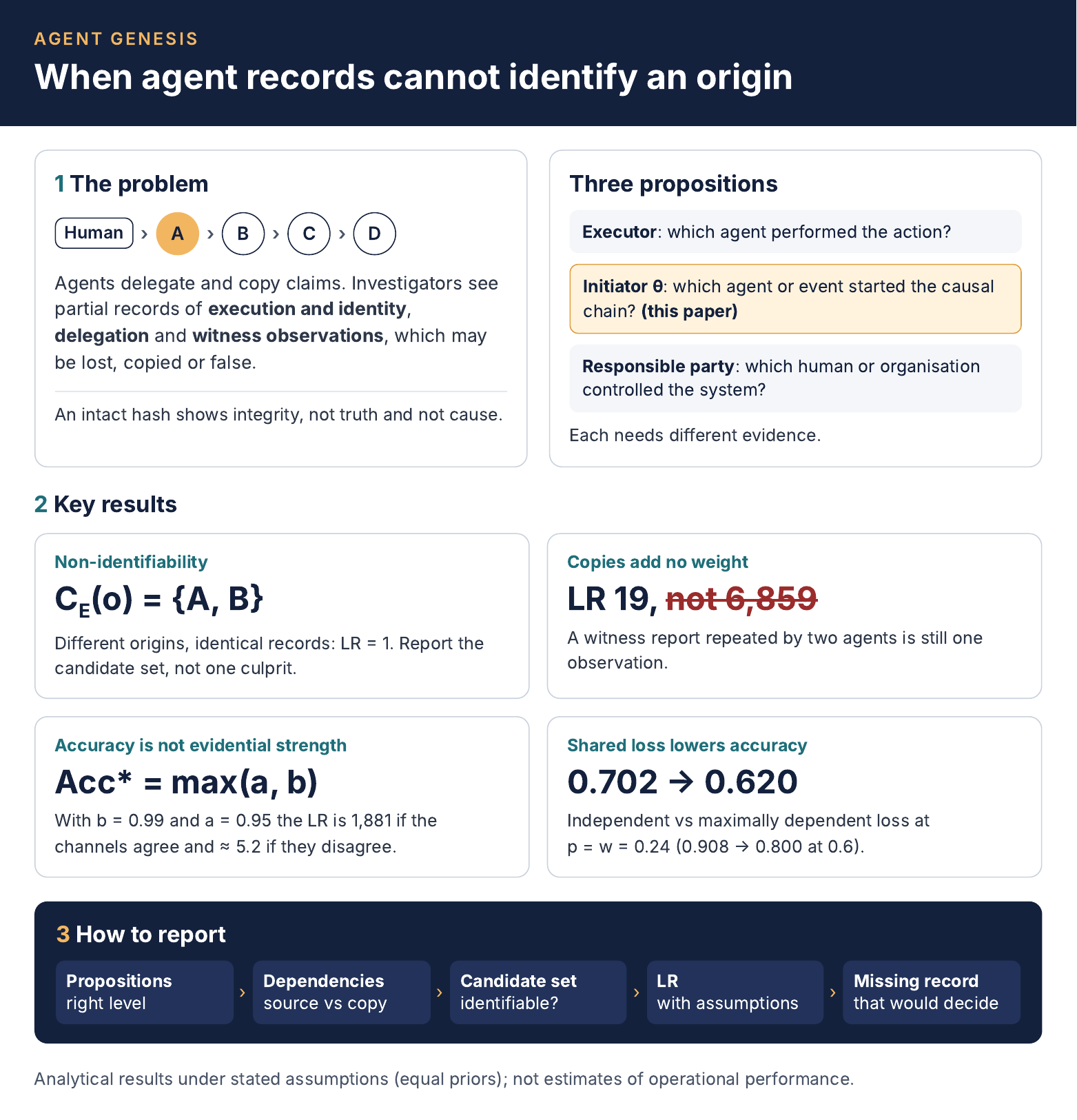}
\caption{Overview of the Agent Genesis framework. (1) A delegation chain leaves partial, possibly dependent records of execution, delegation and observation; attribution questions arise at three levels, each a separate pair of propositions (Section~\ref{sec:levels}), and this paper analyses the initiator $\theta$. (2) The four main results (Sections~\ref{sec:equiv} and~\ref{sec:model2}); numerical values are the worked examples of the paper under its stated assumptions. (3) The reporting structure of Section~\ref{sec:report}.}
\label{fig:overview}
\end{figure}

Our contribution is narrower and is aimed at the forensic scientist who must evaluate and report agent evidence. We ask when the surviving evidence can distinguish competing causal histories, how much weight it carries when it can, and how the result should be expressed when it cannot. We refer to the resulting framework as \emph{Agent Genesis}; Fig.~\ref{fig:overview} gives an overview. The paper makes four contributions:
\begin{enumerate}
\item An evidence model that separates the latent causal history from evidence generation and derivation, that treats integrity, provenance, semantic validity and causal identifiability as distinct properties, and that separates the executor, the initiator and the responsible party of an action (Section~\ref{sec:model}).
\item A formal statement of observational equivalence, the resulting candidate set of origins, and a dependency result showing that records derived from a common source add no likelihood-ratio weight beyond that source (Section~\ref{sec:equiv}).
\item Closed-form results for a two-origin model with fallible provenance, an imperfect witness and dependent evidence loss, including the distinction between classification accuracy and evidential strength (Section~\ref{sec:model2}).
\item A reporting structure in line with evaluative-reporting practice, illustrated on a worked example, and concrete requirements for system design, incident response and procurement (Sections~\ref{sec:report} and~\ref{sec:practice}).
\end{enumerate}

\section{Background and related work}\label{sec:related}

\subsection{Multi-agent execution and security}
Surveys characterise LLM multi-agent systems in terms of agent roles, communication, workflow and infrastructure \cite{guo2024,li2024}. Security research has examined threats across agent workflows, including prompt injection, tool interactions and protocol-level weaknesses \cite{ferrag2025}. SAFEFLOW proposes information-flow controls and transactional mechanisms for trustworthy multi-agent execution \cite{safeflow}. Such work concerns design and prevention. Our question is retrospective: what can an investigator establish from the records that remain after an incident?

\subsection{Agent forensics, auditability and provenance}
HANSARD is closest in its attention to forensic readiness, runtime witnesses, causal graphs and graded attribution \cite{hansard}. Exhibit evaluates typed records and replay against a fixed set of forensic questions per sink \cite{exhibit}. MATracer formulates localisation of the compromised agent, module and units from multi-agent traces \cite{matracer}. Nian et al.\ propose five auditability dimensions, among them responsibility attribution and evidence integrity \cite{nian2026}. Zhao et al.\ require that a claim about an agent names its policy, scope, settling records and decision rule, and allow for an undecidable verdict when required records are lost \cite{zhao2026}. Our identifiability statement is related to that undecidable verdict but differs in two respects: it concerns the origin of a causal chain rather than compliance with a policy, and it covers cases in which all records are present but do not discriminate between the propositions, as well as cases in which evidence is probabilistic rather than decisive.

The W3C PROV data model provides a vocabulary for entities, activities, agents, derivations and responsibility \cite{provdm}; provenance has also been framed as dependency analysis \cite{cheney2014} and data lineage \cite{herschel2017,abiodun2022}. Append-only logs with Merkle-tree inclusion and consistency proofs, as in Certificate Transparency \cite{rfc9162}, and cryptographic accountability for multi-agent pipelines \cite{trace2026} support integrity. Neither a provenance vocabulary nor an integrity mechanism by itself establishes the truth of a claim or guarantees that the relevant causal event was captured.

\subsection{Evaluative reporting of digital evidence}
In evaluative reporting the forensic scientist assesses the probability of the observations under at least two competing propositions and reports a likelihood ratio, leaving prior and posterior odds to the decision maker \cite{enfsi2015,aitken2004}. Propositions can be framed at source, activity or offence level \cite{cook1998}; the question ``which agent originated this state change?'' is an activity-level question. In digital forensics, Casey proposed a certainty scale for digital evidence \cite{casey2002}, Horsman proposed digital evidence certainty descriptors \cite{horsman2020}, and Biedermann and Kotsoglou criticised such descriptors from the standpoint of evaluative reasoning \cite{biedermann2020}. Biedermann and Vuille showed how the absence of data and a one-sided presentation of digital evidence can mislead a court \cite{biedermann2016}. Bayesian networks have been used to structure reasoning about digital evidence \cite{kwan2008}. We use this framework because agent records raise exactly the issues it addresses: dependent items of evidence, missing data, and the separation of evidential weight from prior belief.

\subsection{Causal identifiability}
In causal inference, a quantity is identifiable relative to a class of models when all models compatible with the observed distribution agree on it \cite{pearl2000,pearl2010}; related work distinguishes observational, interventional and counterfactual equivalence \cite{peters2017,verma1990,bongers2021}. We use an analogous but explicitly forensic construction: equivalence is defined relative to a specified evidence-collection process and the observations surviving an incident. Changing the hypothesis class or adding a trustworthy evidence channel can change the equivalence classes.

\section{Evidence model}\label{sec:model}

\subsection{Histories and observations}
Let $\Hset$ be a set of possible complete system histories. A history $H \in \Hset$ contains at least: agent identities and lifecycle events; execution events and their causal relations; security-relevant state transitions, such as a guardrail being enabled, disabled or altered; evidence-generation events, including self-reports, tool records, witnesses and external telemetry; and derivation relations between evidence items, including copying, summarisation, transformation and quotation. Let $\theta(H)$ denote the causal-origin parameter of interest, for example the first agent or event responsible for a specified security-state transition. Let $E$ denote an evidence-collection process. The investigator receives an observation $\Obs(H)$, which may omit, transform, aggregate or lose parts of the history.

\begin{figure}[t]
\centering
\begin{tikzpicture}[
  ev/.style={circle,draw,thick,minimum size=7mm,font=\small},
  rec/.style={rectangle,draw,thick,rounded corners=2pt,minimum width=9mm,minimum height=6mm,font=\small},
  cause/.style={-{Stealth[length=2.2mm]},thick},
  deriv/.style={-{Stealth[length=2.2mm]},thick,dashed},
  gen/.style={-{Stealth[length=1.8mm]},gray,dotted,thick},
  lab/.style={font=\small\itshape,anchor=west}]
\node[ev] (a) at (0,2) {$e_1$};
\node[ev] (b) at (2,2) {$e_2$};
\node[ev] (c) at (4,2) {$e_3$};
\node[ev] (d) at (6,2) {$e_4$};
\draw[cause] (a)--(b); \draw[cause] (b)--(c); \draw[cause] (c)--(d);
\node[rec] (r2) at (2,0) {$r_2$};
\node[rec] (r3) at (4,0) {$r_3$};
\node[rec] (r4) at (6,0) {$r_4$};
\node[rec] (r5) at (8,0) {$r_5$};
\draw[gen] (b)--(r2); \draw[gen] (c)--(r3); \draw[gen] (d)--(r4);
\draw[deriv] (r4)--(r5);
\draw[deriv] (r3) to[bend right=30] (r5);
\node[lab] at (7.2,2) {system-event (causal) graph};
\node[lab] at (8.8,0) {evidence-derivation graph};
\node[font=\scriptsize,gray] at (0,0.0) {$e_1$: no record};
\end{tikzpicture}
\caption{Two graph layers in forensic reconstruction. Solid arrows: causal relations between system events. Dotted arrows: generation of a record by an event. Dashed arrows: derivation of one record from another (copying, summarising). Record $r_5$ repeats content from $r_3$ and $r_4$ and is not an independent observation of any event; event $e_1$ left no record. An edge in the evidence graph does not by itself establish an edge in the causal graph.}
\label{fig:layers}
\end{figure}
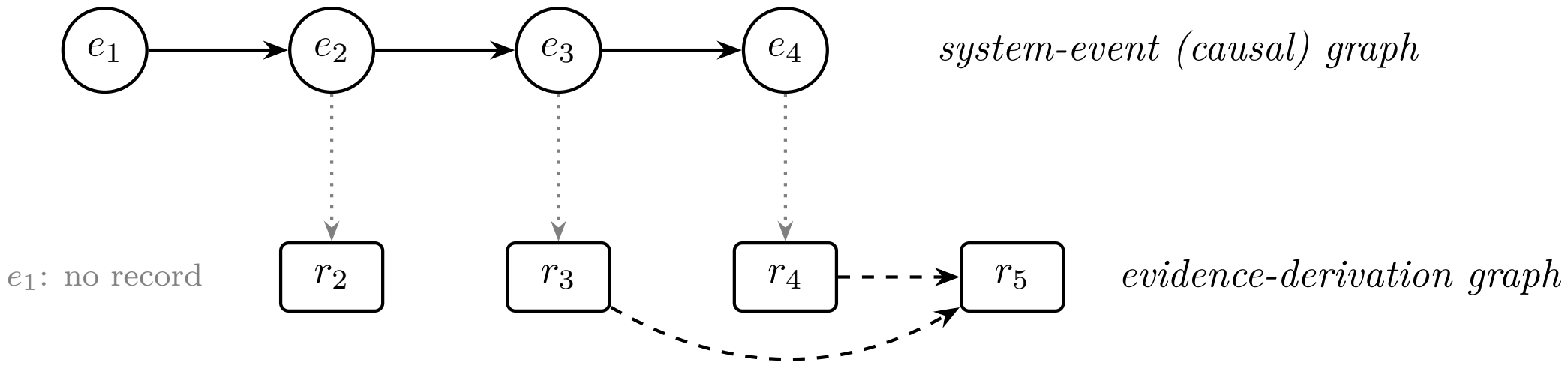

Two graph structures are involved (Fig.~\ref{fig:layers}). The \emph{causal graph} represents relations among agents and system events. The \emph{evidence-derivation graph} represents how records are produced from, copied from, or asserted on the basis of other records. A path in the evidence graph is not automatically a causal path in the system. This distinction is compatible with PROV-DM \cite{provdm}, which records derivation without asserting that the derived statement is true.

\subsection{Four evidentiary dimensions}
\emph{Integrity} concerns whether recorded bytes or data structures have remained unchanged relative to a specified mechanism and trust boundary. \emph{Provenance} concerns the origin and derivation of a record. \emph{Semantic validity} concerns whether the proposition asserted by a record is true. \emph{Causal identifiability} concerns whether the available observations distinguish the causal-origin value from the alternatives admitted by the model. A hash supports integrity checking; it does not, without further assumptions, establish semantic validity or causal origin. A provenance relation can accurately describe who copied a statement without establishing that the statement is true.

\subsection{Execution, initiation and responsibility}\label{sec:levels}
The question ``which agent caused the incident?'' conflates three propositions that require different evidence. The \emph{executor} is the agent instance that technically performed a recorded action; it is supported by execution records, tool and API audit trails and identity-registry bindings. The \emph{initiator} is the agent or event at the start of the causal chain that led to the action, which is the parameter $\theta(H)$ studied in this paper; it is supported by parent--child invocation, delegation and state-transition records. The \emph{responsible party} is the human or organisation that controlled, authorised or deployed the system; it is supported by account, authorisation, governance and control evidence. Delegation separates executor from initiator even when the execution record is authentic and the registry binding is correct, so a reliable record naming the executor does not by itself identify the initiator. Neither technical identity establishes the responsible party. Each level is a separate pair of propositions in the sense of evaluative reporting (Section~\ref{sec:report}), and conclusions at one level must not be carried over to another without evidence for that level.

\section{Observational equivalence, candidate sets and dependency}\label{sec:equiv}

\begin{definition}[Observational equivalence]
For a fixed evidence-collection process $E$, two histories $H_1,H_2\in\Hset$ are observationally equivalent, $H_1 \sim_E H_2$, if $\Obs(H_1)=\Obs(H_2)$. For a stochastic process, they are observationally equivalent if $\Obs(H_1)$ and $\Obs(H_2)$ have the same distribution.
\end{definition}

For deterministic observation processes, $\sim_E$ partitions $\Hset$ into equivalence classes. Adding a source-discriminating observation can split a class.

\begin{definition}[Candidate set]
For an observation $o$, the candidate set of origins is
\[ C_E(o) = \{\theta(H) : H\in\Hset,\ \Obs(H)=o\}. \]
The origin is \emph{identifiable from $o$} relative to $(\Hset,E)$ if $|C_E(o)|=1$.
\end{definition}

\begin{proposition}[Non-identifiability]\label{prop:nonid}
If $H_1,H_2\in\Hset$ satisfy $\theta(H_1)\neq\theta(H_2)$ and $\Obs(H_1)=\Obs(H_2)$, then any deterministic attribution function $f$ of the observation is wrong for at least one of the two histories. If the observation distributions are identical and the two origins have equal prior probability, no decision rule exceeds expected accuracy $1/2$, and every observation has likelihood ratio $1$ for the pair of propositions.
\end{proposition}

\begin{proof}
A deterministic $f$ receives identical input under $H_1$ and $H_2$ and returns one output, which cannot equal both origins. With identical distributions, $P(o\mid H_1)=P(o\mid H_2)$ for all $o$, so the likelihood ratio is $1$, posterior odds equal prior odds, and with equal priors any rule, randomised or not, attains expected accuracy $1/2$.
\end{proof}

The proposition is elementary, and we state it because its consequence for reporting is not: when $|C_E(o)|>1$, a report that names a single origin goes beyond the evidence, whatever the sophistication of the method that produced the name. It does not claim that attribution is generally impossible or that any particular deployed system is non-identifiable.

\begin{remark}[Selective and adversarial missingness]
Proposition~\ref{prop:nonid} treats the collection process as fixed across the compared histories. In operational incidents, missingness may depend on $\theta(H)$; a compromised agent may suppress its telemetry or trigger retention truncation. If the surviving observation remains identical across histories, Proposition~\ref{prop:nonid} applies unchanged. If the pattern of missingness differs in distribution between histories, it is informative only to the extent that the loss mechanism has been independently characterised. Without such a model, treating an absent record as neutral, or as evidence of tampering, introduces an unquantified bias; compare the discussion of absent data in \cite{biedermann2016}.
\end{remark}

The next result formalises the intuition that evidence volume is not evidence independence.

\begin{proposition}[Derived records add no weight]\label{prop:deriv}
Let $R$ be a set of source records and let $R'$ be records derived from $R$ by a process whose distribution, given $R$, does not depend on the origin: $P(R'\mid R,\theta)=P(R'\mid R)$. Then for any two origins $\theta_A,\theta_B$,
\[ \LR(R,R') = \frac{P(R,R'\mid\theta_A)}{P(R,R'\mid\theta_B)} = \frac{P(R\mid\theta_A)}{P(R\mid\theta_B)} = \LR(R). \]
\end{proposition}

\begin{proof}
$P(R,R'\mid\theta)=P(R\mid\theta)P(R'\mid R,\theta)=P(R\mid\theta)P(R'\mid R)$; the second factor cancels in the ratio.
\end{proof}

If $k$ agents each repeat a single witness report with $\LR=19$, treating the $k+1$ records as conditionally independent yields $19^{k+1}$, whereas the correct value is $19$. The condition $P(R'\mid R,\theta)=P(R'\mid R)$ is itself an assumption: if a compromised agent copies or summarises differently from an uncompromised one, the derivation process carries information about the origin and must be modelled. In the evidence-derivation graph of Fig.~\ref{fig:layers}, the proposition licenses evaluating only the records without in-graph parents, provided the derivation edges are known and origin-independent. This is the formal reason why derivation links must be preserved.

\section{A two-history construction}\label{sec:construction}

Consider agents $A$, $B$, $C$, $D$ and $E$ (Fig.~\ref{fig:construction}). In history $H_A$, agent $A$ is the origin of a compromised state that later affects $C$; in $H_B$, agent $B$ is the origin, and the subsequent state of $C$ is otherwise identical. Agents $D$ and $E$ each copy or restate the claim emitted by $C$. The surviving records contain the same identifiers, claims, timestamps, derivation relations and integrity digests in both histories, and do not include the transition that distinguishes $A$ from $B$. Thus $\theta(H_A)=A$, $\theta(H_B)=B$ and $\Obs(H_A)=\Obs(H_B)$, so $C_E(o)=\{A,B\}$. The records of $D$ and $E$ add copies but, by Proposition~\ref{prop:deriv}, no weight. The construction is synthetic and is not a claim about a particular agent framework.

\begin{figure}[t]
\centering
\begin{tikzpicture}[
  ag/.style={circle,draw,thick,minimum size=7mm,font=\small},
  hid/.style={circle,draw,thick,dashed,minimum size=7mm,font=\small,gray},
  cause/.style={-{Stealth[length=2.2mm]},thick},
  miss/.style={-{Stealth[length=2.2mm]},thick,dashed,gray},
  copy/.style={-{Stealth[length=2.2mm]},thick,densely dotted}]
\begin{scope}
\node[font=\small\bfseries] at (1.6,1.5) {History $H_A$};
\node[ag,fill=black!12] (A1) at (0,0.6) {$A$};
\node[ag] (B1) at (0,-0.6) {$B$};
\node[ag] (C1) at (1.8,0) {$C$};
\node[ag] (D1) at (3.4,0.6) {$D$};
\node[ag] (E1) at (3.4,-0.6) {$E$};
\draw[miss] (A1)--(C1);
\draw[copy] (C1)--(D1); \draw[copy] (C1)--(E1);
\end{scope}
\begin{scope}[xshift=6.2cm]
\node[font=\small\bfseries] at (1.6,1.5) {History $H_B$};
\node[ag] (A2) at (0,0.6) {$A$};
\node[ag,fill=black!12] (B2) at (0,-0.6) {$B$};
\node[ag] (C2) at (1.8,0) {$C$};
\node[ag] (D2) at (3.4,0.6) {$D$};
\node[ag] (E2) at (3.4,-0.6) {$E$};
\draw[miss] (B2)--(C2);
\draw[copy] (C2)--(D2); \draw[copy] (C2)--(E2);
\end{scope}
\node[font=\small,align=center] at (4.7,-1.7) {Surviving records identical: claims of $C$, copies by $D$ and $E$, digests, timestamps.\\ Not recorded: the origin-to-$C$ transition (dashed). Shaded: true origin.};
\end{tikzpicture}
\caption{Constructive example of observational equivalence. The hidden origin differs between $H_A$ and $H_B$, while the surviving downstream records are identical. The missing origin-to-$C$ transition is exactly the information required to distinguish the histories; the copies held by $D$ and $E$ do not supply it.}
\label{fig:construction}
\end{figure}

\section{Additional evidence channels: closed-form results}\label{sec:model2}

We now ask how much two additional channels can separate $H_A$ from $H_B$: a source-bound provenance record and an independent witness. The model is small enough that every result can be stated in closed form, so no simulation is needed.

\subsection{Assumptions}
There are two candidate origins $\theta\in\{A,B\}$. Baseline records have identical distributions under both origins. A source-bound provenance record survives with probability $p$ and, when it survives, reports the true origin with probability $b$ and the other origin with probability $1-b$. A witness record survives with probability $w$ and reports the true origin with probability $a$ and the other with probability $1-a$, with $a,b\in[1/2,1]$. Both channels are present with probability $q$, where $\max(0,p+w-1)\le q\le\min(p,w)$; independent loss corresponds to $q=pw$, and $q>pw$ to positive dependence, for example a shared log pipeline. Survival does not depend on $\theta$ and is observable (the investigator knows which channels are present), and the reports of the two channels are conditionally independent given $\theta$ and survival. Effective survival probabilities combine capture and loss, e.g.\ $p=c_p(1-\ell)$ for capture probability $c_p$ and loss probability $\ell$.

\subsection{Distinguishability and accuracy}
Let $P_A$ and $P_B$ be the observation distributions under the two origins, and $\TV(P_A,P_B)=\tfrac12\sum_x|P_A(x)-P_B(x)|$ their total-variation distance.

\begin{proposition}\label{prop:tv}
Under the assumptions above,
\begin{equation}
\TV(P_A,P_B) = p(2b-1) + w(2a-1) - q\,\bigl(2\min(a,b)-1\bigr), \label{eq:tv}
\end{equation}
and the Bayes-optimal accuracy under equal priors is $\mathrm{Acc}^* = \tfrac12\bigl(1+\TV(P_A,P_B)\bigr)$.
\end{proposition}

\begin{proof}
Condition on which channels survive. With neither, the observation distributions coincide (contribution $0$). With only provenance, probability $p-q$, the observation is a binary report with total-variation distance $2b-1$; with only the witness, probability $w-q$, it is $2a-1$. With both, probability $q$, the four report pairs give $\tfrac12\sum|P_A-P_B| = (a+b-1)+|a-b| = 2\max(a,b)-1$. Survival patterns are observable and have the same probability under both origins, so the total-variation distance is the probability-weighted sum, which rearranges to~\eqref{eq:tv}. The accuracy expression is the standard Bayes risk for two equiprobable hypotheses.
\end{proof}

For $b=1$ and $q=pw$, Equation~\eqref{eq:tv} reduces to $\TV=p+(1-p)(2a-1)w$. We verified Equation~\eqref{eq:tv} against exact enumeration of all observation outcomes for 20{,}000 random parameter settings; the largest absolute difference was $3\times10^{-16}$.

\begin{corollary}[Accuracy is set by the stronger channel]\label{cor:max}
When both channels survive, the Bayes-optimal decision follows the more reliable channel, and its accuracy is $\max(a,b)$. Adding a weaker channel to a stronger one does not change the optimal accuracy.
\end{corollary}

\noindent This follows from the both-channels case in the proof of Proposition~\ref{prop:tv}: $\tfrac12(1+2\max(a,b)-1)=\max(a,b)$. When the reports agree, both point to the same origin; when they disagree, the posterior favours the report of the more reliable channel.

The likelihood ratio, in contrast, depends on both channels. With $b=0.99$ and $a=0.95$, a provenance report of $A$ alone gives $\LR=99$; agreement with a witness report of $A$ gives $99\times19=1881$; disagreement gives $99/19\approx5.2$. The weaker channel thus changes the strength of support in a single case without changing the expected accuracy of a forced decision. This is a concrete instance of why evaluative reporting expresses evidential strength rather than a categorical attribution: the two quantities answer different questions.

\begin{corollary}[Dependent loss]\label{cor:dep}
For fixed marginal survival probabilities, $\TV$ decreases linearly in $q$ with slope $-(2\min(a,b)-1)$. Positive dependence between channel losses therefore lowers attainable accuracy below the value computed under independence.
\end{corollary}

\begin{figure}[t]
\centering
\includegraphics[width=\textwidth]{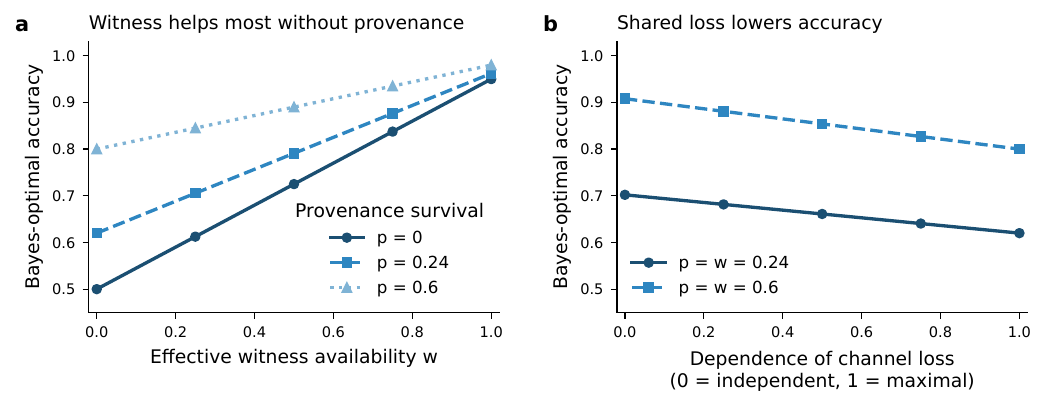}
\caption{Bayes-optimal accuracy from Equation~\eqref{eq:tv}, equal priors, witness accuracy $a=0.95$, exact provenance ($b=1$). (a) Accuracy against effective witness availability under independent loss, for three provenance survival probabilities. (b) Accuracy against dependence of channel loss, with $q$ moved linearly from $pw$ (independent) to $\min(p,w)$ (maximal positive dependence). Values are model implications, not empirical performance estimates.}
\label{fig:sens}
\end{figure}

Table~\ref{tab:results} gives selected values, and Fig.~\ref{fig:sens} shows the two effects. At $p=w=0.24$, accuracy falls from $0.702$ under independent loss to $0.620$ under maximal positive dependence; at $p=w=0.6$ it falls from $0.908$ to $0.800$. An independence assumption in a readiness assessment can therefore overstate the attribution capability of a system whose channels share infrastructure.

\begin{table}[t]
\centering
\caption{Closed-form total-variation distance and Bayes-optimal accuracy under equal priors, witness accuracy $a=0.95$. Loss: independent ($q=pw$) or maximally dependent ($q=\min(p,w)$).}
\label{tab:results}
\begin{tabular}{rrrlrr}
\toprule
$p$ & $w$ & $b$ & loss & $\TV$ & $\mathrm{Acc}^*$\\
\midrule
0.00 & 0.00 & 1.00 & independent & 0.000 & 0.500\\
0.00 & 0.30 & 1.00 & independent & 0.270 & 0.635\\
0.21 & 0.21 & 1.00 & independent & 0.359 & 0.680\\
0.24 & 0.24 & 1.00 & independent & 0.404 & 0.702\\
0.24 & 0.24 & 1.00 & dependent & 0.240 & 0.620\\
0.24 & 0.24 & 0.99 & independent & 0.399 & 0.700\\
0.24 & 0.24 & 0.99 & dependent & 0.235 & 0.618\\
0.60 & 0.60 & 1.00 & independent & 0.816 & 0.908\\
0.60 & 0.60 & 1.00 & dependent & 0.600 & 0.800\\
0.00 & 1.00 & 1.00 & -- & 0.900 & 0.950\\
1.00 & 1.00 & 0.99 & -- & 0.980 & 0.990\\
\bottomrule
\end{tabular}
\end{table}

\subsection{Asymmetric and fallible evidence}
If the witness errs asymmetrically, reporting $A$ under $A$ with probability $a_A$ and $B$ under $B$ with probability $a_B$, its likelihood ratios are $a_A/(1-a_B)$ for a report of $A$ and $(1-a_A)/a_B$ for a report of $B$, and its total-variation distance is $a_A+a_B-1$. A witness that is more often right about one origin than the other therefore supports the two propositions with unequal strength, and a single accuracy figure is not an adequate description of it. Likewise, a provenance record with $b=1$ yields an unbounded likelihood ratio, which is a property of the model rather than of any real logging system: in practice $1-b$ must reflect validated estimates of misattribution, signing-boundary compromise, identity misbinding and key compromise.

\section{Evaluative reporting of agent evidence}\label{sec:report}

The preceding results suggest a structure for reports on the origin of an agent incident. It follows evaluative-reporting guidance \cite{enfsi2015} and adds an explicit identifiability statement.
\begin{enumerate}
\item \textbf{Propositions.} State at least two competing activity-level propositions \cite{cook1998}, e.g.\ ``agent $A$ initiated the disabling of the guardrail'' and ``agent $B$ initiated it'', and the hypothesis space $\Hset$ considered. State explicitly whether the propositions concern the executor, the initiator or the responsible party (Section~\ref{sec:levels}).
\item \textbf{Observations and dependency structure.} List the records used, separate source records from derived records, and state the derivation relations relied on.
\item \textbf{Identifiability statement.} Report the candidate set $C_E(o)$ and state whether the origin is identifiable relative to the stated model. If it is not, say so explicitly.
\item \textbf{Likelihood ratio and assumptions.} Where the observations discriminate, give the likelihood ratio and the reliability, independence and loss assumptions on which it rests, without multiplying across derived records (Proposition~\ref{prop:deriv}).
\item \textbf{Discriminating evidence.} State which record would separate the remaining propositions and whether it is realistically recoverable.
\end{enumerate}

\paragraph{Worked example.} In the construction of Section~\ref{sec:construction}, suppose that the investigator also recovers a witness record reporting origin $A$, and that the records of $D$ and $E$ repeat that report. Under the model of Section~\ref{sec:model2} with $a=0.95$, the baseline records give $\LR=1$ and the copies held by $D$ and $E$ give no additional weight, so the observations as a whole give $\LR=19$ in favour of the first proposition, not $19^3=6859$. The candidate set remains $\{A,B\}$, because a report with $1-a>0$ is possible under either origin. The report would state that the observations are about 19 times more probable if $A$ is the origin than if $B$ is, that the value depends on the assumed witness reliability, and that a provenance record of the origin-to-$C$ transition is the evidence that would discriminate further. The value 19 is a model-based illustration; it is not a general evidential-strength scale, and a verbal equivalent would require a domain- and jurisdiction-appropriate framework.

\section{Practical implications}\label{sec:practice}

\paragraph{Design.} Forensic readiness is an architectural property of an agent system, not a logging task added after deployment. A system that records only the final tool call may preserve an accurate account of the immediate action while losing how the action became possible. Runtime records should identify the agent instance, the parent or delegating agent, task and execution identifiers, the tool invocation, security-relevant state transitions and the time basis of the logging component. Records should keep explicit links to the records from which they were copied, summarised or retrieved, and distinguish direct observations from inherited assertions; Proposition~\ref{prop:deriv} applies only if these links exist. Integrity mechanisms should be bound to meaningful provenance: what was signed, by which component, under which identity and key, and at which stage. Channels intended to corroborate one another should not share a single point of failure (Corollary~\ref{cor:dep}).

\paragraph{Incident response.} Preservation should start before the system is restarted, redeployed or allowed to clean up transient state. Relevant material includes agent and orchestration logs, tool and API audit trails, task queues, memory and retrieval references, policy and guardrail state, model and prompt versions, identity and key records, and the configuration that governed delegation. Original records and metadata should remain separately identifiable from derived timelines.

\paragraph{Procurement and assurance.} Organisations can ask vendors whether a platform supports exportable, tamper-evident records; stable agent and task identifiers; parent--child and delegation links; provenance for retrieved and summarised content; qualified clocks; and retention of security-state changes. These capabilities should be tested with scenarios in which records are missing, duplicated, delayed or derived from a common upstream claim. Extensive logs are not by themselves evidence that the logs support independent corroboration. Table~\ref{tab:practice} summarises audit questions per dimension.

\begin{table}[t]
\centering
\caption{Evidentiary dimensions and corresponding audit questions.}
\label{tab:practice}
\small
\begin{tabularx}{\textwidth}{>{\raggedright\arraybackslash}p{2.1cm}>{\raggedright\arraybackslash}X>{\raggedright\arraybackslash}X>{\raggedright\arraybackslash}X}
\toprule
Dimension & Typical mechanism & Primary failure mode & Audit question\\
\midrule
Integrity & Hashes, signatures, append-only or Merkle logs & Intact record with false, incomplete or spoofed content; key compromise & What payload is signed, by which component and key, and how is key compromise detected?\\
Provenance & PROV-style lineage, stable claim and task identifiers, parent--child links & Copied or summarised claims counted as independent corroboration & Do forwarded claims and summaries keep links to their source records?\\
Semantic validity & Independent telemetry, tool/API ground-truth logs, runtime witnesses & Self-reporting bias, fabricated justifications, clock error & Can an asserted action be checked against a source independent of the agent?\\
Causal identifiability & Source-bound origin capture across delegation and state-transition boundaries & Histories remain observationally equivalent because origin links are missing & When records are dropped, delayed or duplicated, does the platform expose competing histories rather than force a single culprit?\\
\bottomrule
\end{tabularx}
\end{table}

These recommendations are design implications of the framework and the analytical model, not empirically validated controls.

\section{Limitations}\label{sec:limits}
The work is theoretical. The histories are stylised, the analytical model has two candidate origins and two additional channels, and all parameter values are illustrative rather than estimated. Reports of the two channels are assumed conditionally independent given the origin; a witness that relies on the same upstream record as the provenance channel violates this assumption and must be treated under Proposition~\ref{prop:deriv}. Loss dependence is modelled only through the joint survival probability. The model omits compromised signing keys, colluding or adaptive witnesses, identity spoofing, clock manipulation, privacy constraints, legal admissibility and examiner variation, and no reconstruction method is evaluated on operational traces. An empirical demonstration on a deployed agent framework, in which two runs with different origins produce indistinguishable records, is the most important next step.

The formal results are conditional on the hypothesis space and observation process. An investigator may not know every plausible history or every process that generated the records, so a candidate set derived from an incomplete model need not contain every real-world explanation. Model criticism and sensitivity analysis remain necessary.

\section{Conclusion}
The forensic challenge in multi-agent systems is not to find the agent closest to a harmful action but to determine whether the surviving evidence can distinguish competing causal histories, and with what strength. When different origins produce identical observations, the origin is not identifiable from those observations, and a report should give the candidate set. Records derived from a common source add no weight beyond that source. When additional channels exist, classification accuracy is bounded by the stronger channel, while the likelihood ratio reflects all of them; and shared failure of channels lowers what can be achieved. The practical implications are to preserve evidence lineage, to keep corroborating channels independent, to distinguish integrity from semantic validity, and to report non-identifiability when the evidence does not support a unique origin.

\section*{Data and code availability}
All quantitative results follow from Equation~\eqref{eq:tv}. An ancillary Python script (\texttt{verify\_identi\-fiability\_model.py}, standard library only) verifies the equation by exact enumeration and regenerates Table~\ref{tab:results}; Fig.~\ref{fig:sens} is computed from the same closed form. No operational agent logs or personal data were used.

\section*{Declaration of competing interest}
The author serves as an editor of \emph{Forensic Science International: Digital Investigation} and had no role in the editorial handling of this manuscript. The author declares no other competing interests.

\section*{Declaration of generative AI and AI-assisted technologies in the manuscript preparation process}
During the preparation of this work the author used ChatGPT (OpenAI) and Claude (Anthropic) to assist with structuring, language revision, checking of derivations and preparation of figure code. All figures were drawn from code or as diagrams; no generated images are included. The author reviewed and edited all content, verified the derivations and references, and takes full responsibility for the content of the publication.

\section*{CRediT authorship contribution statement}
\textbf{Zeno Geradts:} Conceptualization, Formal analysis, Methodology, Visualization, Writing -- original draft, Writing -- review \& editing.


\begin{thebibliography}{99}\small
\bibitem{guo2024} T.~Guo et al. Large language model based multi-agents: A survey of progress and challenges. arXiv:2402.01680, 2024.
\bibitem{li2024} X.~Li, S.~Wang, S.~Zeng, Y.~Wu, Y.~Yang. A survey on LLM-based multi-agent systems: Workflow, infrastructure, and challenges. Vicinagearth 1:9, 2024. doi:10.1007/s44336-024-00009-2.
\bibitem{yu2025} M.~Yu et al. A survey on trustworthy LLM agents: Threats and countermeasures. arXiv:2503.09648, 2025.
\bibitem{hansard} C.~Sardianos et al. HANSARD: A reference architecture for forensic readiness, runtime witnessing, and graded attribution in autonomous multi-agent AI systems. arXiv:2608.22512, 2026.
\bibitem{exhibit} J.~Zhang, H.~Xia, S.~Wu, C.~Li, J.~Yue, B.~Tu. Forensic answerability: When do AI agent records support a claim? arXiv:2612.02531, 2026.
\bibitem{matracer} A.~Gao, Y.~Quan, Y.~Xia, Z.~Liu, M.~Fang. Forensic localization in LLM multi-agent systems. arXiv:2612.09438, 2026.
\bibitem{nian2026} Y.~Nian, A.~Yuan, H.~Zhang, J.~Li, Y.~Zhao. Auditable agents. arXiv:2604.05485, 2026.
\bibitem{zhao2026} Y.~Zhao, J.~Li, L.~Li, Y.~Nian, J.~Liu, X.~Zhou, X.~Hu. Auditable claims about AI agents. arXiv:2610.07459, 2026.
\bibitem{gruber2026} J.~Gruber, J.-N.~Hilgert. Foundations for agentic AI investigations from the forensic analysis of OpenClaw. arXiv:2604.05589, 2026.
\bibitem{wang2026} Y.~Wang et al. From agent traces to trust: A survey of evidence tracing and execution provenance in LLM agents. arXiv:2606.04990, 2026.
\bibitem{ferrag2025} M.~A.~Ferrag et al. From prompt injections to protocol exploits: Threats in LLM-powered AI agents workflows. arXiv:2506.23260, 2025.
\bibitem{safeflow} P.~Li et al. SAFEFLOW: A principled protocol for trustworthy and transactional autonomous agent systems. arXiv:2506.07564, 2025.
\bibitem{provdm} L.~Moreau, P.~Missier (eds.). PROV-DM: The PROV data model. W3C Recommendation, 30 April 2013.
\bibitem{cheney2014} J.~Cheney, A.~Ahmed, U.~A.~Acar. Provenance as dependency analysis. Mathematical Structures in Computer Science 21(6):1301--1337, 2011.
\bibitem{herschel2017} M.~Herschel, R.~Diestelk\"amper, H.~Ben Lahmar. A survey on provenance: What for? What form? What from? The VLDB Journal 26(6):881--906, 2017. doi:10.1007/s00778-017-0486-1.
\bibitem{abiodun2022} O.~I.~Abiodun, M.~Alawida, A.~E.~Omolara, A.~Alabdulatif. Data provenance for cloud forensic investigations, security, challenges, solutions and future perspectives: A survey. Journal of King Saud University -- Computer and Information Sciences 34(10B):10217--10245, 2022. doi:10.1016/j.jksuci.2022.10.018.
\bibitem{rfc9162} B.~Laurie, E.~Messeri, R.~Stradling. Certificate Transparency Version 2.0. RFC 9162, IETF, December 2021.
\bibitem{trace2026} B.~Vijayakumar, S.~K.~Varadaraju, L.~B.~Baskaran. TRACE: Tamper-resistant accountability and cryptographic evidence for multi-agent AI systems. In Proc.\ 2026 IEEE 12th Conference on Big Data Security on Cloud, pp.~90--95, 2026. doi:10.1109/BigDataSecurity69476.2026.00021.
\bibitem{enfsi2015} European Network of Forensic Science Institutes. ENFSI Guideline for Evaluative Reporting in Forensic Science. Version 3.0, 2015.
\bibitem{aitken2004} C.~G.~G.~Aitken, F.~Taroni. Statistics and the Evaluation of Evidence for Forensic Scientists. 2nd ed., Wiley, 2004.
\bibitem{cook1998} R.~Cook, I.~W.~Evett, G.~Jackson, P.~J.~Jones, J.~A.~Lambert. A hierarchy of propositions: deciding which level to address in casework. Science \& Justice 38(4):231--239, 1998.
\bibitem{casey2002} E.~Casey. Error, uncertainty, and loss in digital evidence. International Journal of Digital Evidence 1(2), 2002.
\bibitem{horsman2020} G.~Horsman. Digital evidence certainty descriptors (DECDs). Forensic Science International: Digital Investigation 32:200896, 2020.
\bibitem{biedermann2020} A.~Biedermann, K.~N.~Kotsoglou. Digital evidence exceptionalism? A review and discussion of conceptual hurdles in digital evidence transformation. Forensic Science International: Synergy 2, 2020. doi:10.1016/j.fsisyn.2020.08.004.
\bibitem{biedermann2016} A.~Biedermann, J.~Vuille. Digital evidence, `absence' of data and ambiguous patterns of reasoning. Digital Investigation 16:S86--S95, 2016.
\bibitem{kwan2008} M.~Kwan, K.-P.~Chow, F.~Law, P.~Lai. Reasoning about evidence using Bayesian networks. In I.~Ray, S.~Shenoi (eds.), Advances in Digital Forensics IV, IFIP 285, pp.~275--289, Springer, 2008. doi:10.1007/978-0-387-84927-0\_22.
\bibitem{pearl2000} J.~Pearl. Causality: Models, Reasoning, and Inference. Cambridge University Press, 2000.
\bibitem{pearl2010} J.~Pearl. The foundations of causal inference. Sociological Methodology 40(1):75--149, 2010. doi:10.1111/j.1467-9531.2010.01228.x.
\bibitem{peters2017} J.~Peters, D.~Janzing, B.~Sch\"olkopf. Elements of Causal Inference: Foundations and Learning Algorithms. MIT Press, 2017.
\bibitem{verma1990} T.~S.~Verma, J.~Pearl. On the equivalence of causal models. In Proc.\ Sixth Conference on Uncertainty in Artificial Intelligence (UAI), 1990. arXiv:1304.1108.
\bibitem{bongers2021} S.~Bongers, P.~Forr\'e, J.~Peters, J.~M.~Mooij. Foundations of structural causal models with cycles and latent variables. The Annals of Statistics 49(5):2885--2915, 2021. doi:10.1214/21-AOS2064.
\end{thebibliography}
\end{document}